\documentclass[9pt,twocolumn,a4paper]{extarticle}
\usepackage[T1]{fontenc}
\usepackage[utf8]{inputenc}
\usepackage{textcomp}
\usepackage{newtxtext,newtxmath}
\usepackage[scaled=0.92]{helvet}
\usepackage[a4paper,left=15mm,right=15mm,top=15mm,bottom=16mm,columnsep=6mm,footskip=8mm]{geometry}
\usepackage{microtype}
\usepackage{amsmath}
\usepackage{graphicx}
\usepackage{array}
\usepackage[font={footnotesize},labelfont={bf,sf},labelsep=none,justification=justified,singlelinecheck=false,skip=4pt]{caption}
\usepackage[numbers,sort&compress]{natbib}
\usepackage{titlesec}
\usepackage{xcolor}
\usepackage{balance}
\usepackage[hidelinks]{hyperref}

\DeclareCaptionLabelFormat{bar}{#1~#2\hspace{0.4em}\textbar\hspace{0.4em}}
\titleformat{\section}{\sffamily\bfseries\normalsize}{}{0pt}{}
\titlespacing*{\section}{0pt}{7pt plus 2pt minus 1pt}{2pt}
\titleformat{\paragraph}[runin]{\sffamily\bfseries\footnotesize}{}{0pt}{}[.]
\titlespacing*{\paragraph}{0pt}{3pt plus 1pt}{0.5em}
\newcommand{\pl}[1]{\textbf{#1}}

\title{Benchmarking Quantum Models for Climate Modeling and Earth Observation: Capacity, Generalization, and Potential Quantum Advantage}
\author{Soronzonbold Otgonbaatar}

\begin{document}
\twocolumn[%
\begin{@twocolumnfalse}
{\sffamily\bfseries\fontsize{16}{19}\selectfont\raggedright
Benchmarking Quantum Models for Climate Modeling and Earth Observation: Capacity, Generalization, and Potential Quantum Advantage\par}
\vspace{6pt}
{\sffamily\normalsize Soronzonbold Otgonbaatar\textsuperscript{*}\par}
\vspace{6pt}
{\bfseries\small\noindent
Quantum machine learning (QML) and quantum algorithms are studied for the classification of Earth
observation (EO) images and for weather and climate models. However, most studies test a QML model on
data from the same source as its training data, and often without a classical counterpart on the same
inputs. Hence, it remains unclear whether the reported accuracy carries over to unseen data and
whether it stems from the quantum model or from its inputs. We benchmark quantum, quantum-inspired,
and conventional models from the existing peer-reviewed literature on unseen data: 14
models trained on EuroSAT are tested on a Sentinel-2 scene of Berlin outside the training set,
13 pixel classifiers are tested on held-out blocks of hyperspectral scenes, and
a circuit serves as a component of the two-scale Lorenz-96 system at five forcings. All
circuits are simulated exactly. We found that (1)~the accuracy on the held-out blocks of Pavia
University is on average 17 points below the accuracy beside the training pixels; (2)~the
best quantum models are as accurate as the classical model on the same inputs, whereas the entangling
kernel is behind; (3)~the input features contribute more to the accuracy than the model family; (4)~a
model with a higher effective dimension is not more accurate; and (5)~in the climate model, the
quantum circuit model is as accurate as the neural network with the same number of parameters in the
climate of its training, whereas outside it the circuit loses more accuracy unless its rotation
angles are bounded. Frontier large language models, Claude Fable~5.2 and OpenAI Codex, generated and
iteratively refined the code of the benchmark and ran the experiments from the articles we provided.
Hence, the quantum methods work well on these tasks, at the level of their classical counterparts and
surprisingly better in some instances.\par}
\vspace{10pt}
\end{@twocolumnfalse}]
{\renewcommand{\thefootnote}{*}\footnotetext{contact: sornbold@gmail.com}}

\noindent
Earth observation (EO) satellites deliver multispectral and hyperspectral images, and the
classification of their pixels or patches into land-cover classes is a standard machine learning
task. Quantum machine learning (QML), i.e., learning models in which a quantum computer evaluates a
part of the model, has been studied for this task with quantum kernels
\cite{havlicek2019supervised,delilbasic2021quantum}, circuit classifiers
\cite{gawron2020multi,otgonbaatar2022classification}, hybrid networks \cite{sebastianelli2022circuit},
formulations for a quantum annealer \cite{cavallaro2020approaching,otgonbaatar2021quantum}, and
quantum-inspired tensor networks \cite{otgonbaatar2023quantumb}. QML is also proposed for weather and
climate models \cite{tennie2023quantum,schwabe2025opportunities}, e.g., as a parameterization, which
estimates the effect of the unresolved scales on the resolved ones \cite{pastori2026quantum}.

However, the common evaluation of these models leaves two questions open. First, the training and the
test pixels are usually drawn at random from the same scene. A test pixel is then a neighbour of a
training pixel, and for conventional classifiers such a split overestimates the accuracy
\cite{liang2017sampling,geiss2017effect}. Second, a quantum model usually receives only a few
features, and it is often compared with a conventional model on other inputs, or with none. In the
wider QML literature, the authors of the article \cite{bowles2024better} found that out-of-the-box
classical models outperformed popular quantum classifiers, and the authors of the article
\cite{huang2021power} developed a test of whether a quantum kernel can predict better than a
classical kernel. Beyond one fidelity kernel \cite{delilbasic2026large}, to our knowledge, the EO
models have not been compared under one protocol that tests them on unseen ground beside classical
counterparts on the same inputs. A quantum parameterization is likewise scored outside the climate
model, on data from the climate of its training \cite{pastori2026quantum}.

Hence, we test published quantum, annealing, and tensor-network models on data that they have not
seen, each beside its classical counterpart, i.e., a conventional model that differs from it in one
thing only, e.g., a Gaussian (RBF) kernel in place of the quantum kernel on the same inputs. We
simulate every circuit exactly and solve every annealing formulation by simulated annealing, so
that the results concern the formulations of the models and not quantum hardware. The quantum methods
work well on these EO tasks and as a component of a small climate model: the best quantum models are
as accurate as the classical model on the same inputs. In some comparisons a quantum or
quantum-inspired model is more accurate than its classical counterpart, but another classical model
is then more accurate than both, and no result shows a quantum advantage.

\begin{figure*}[t]
\centering
\includegraphics[width=\textwidth]{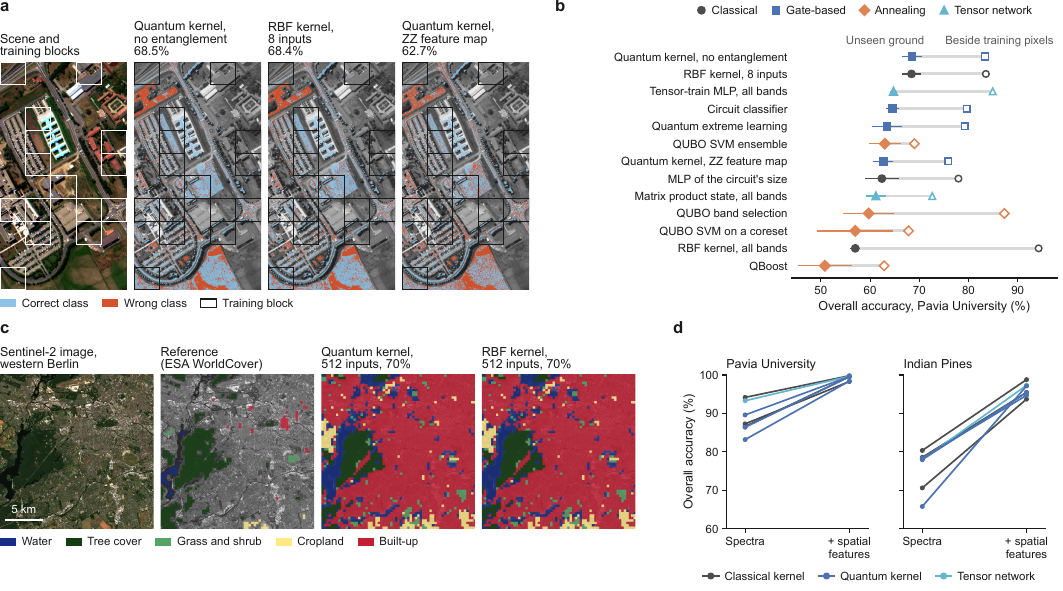}
\caption{\textbf{Accuracy beside the training data and on unseen ground.} \pl{a},~Errors of three
kernels with eight inputs on Pavia University, for the first training draw; the percentage is the overall
accuracy on the held-out blocks, averaged over three training draws. \pl{b},~Overall accuracy of
the 13 pixel classifiers on the held-out blocks (filled) and on the unseen pixels of the
training blocks (open), with one standard deviation over three training draws. \pl{c},~Land cover of
the Berlin scene predicted by two kernels trained on EuroSAT; the reference is coloured where one
land-cover group covers at least 90\% of a patch, and the percentage is the agreement with it,
averaged over the groups and over three runs, of which the maps show the first. \pl{d},~Overall accuracy of seven models under the random split with 10\%
training pixels, before and after spatial features are added. Contains modified Copernicus Sentinel
data 2026; \copyright{} ESA WorldCover project 2021.}\label{fig:ground}
\end{figure*}

\section{Unseen ground is harder than pixels beside the training data}

We cut each hyperspectral scene into blocks, draw the training pixels from 30\% of the blocks, and
score every model twice: on the unseen pixels of the training blocks and on the held-out blocks. On
Pavia University, the 13 pixel classifiers lose 17 points on average between
the two tests, quantum and classical alike (Fig.~\ref{fig:ground}b). The support vector machine (SVM)
with an RBF kernel on all bands falls from 94.3\% to 57.0\%. Inside the
training blocks, most labelled pixels are classified correctly, and outside them whole fields are
wrong (Fig.~\ref{fig:ground}a).

Image patches behave in the same way. For the four models on the 512 output values of a pretrained
ResNet18 network, the agreement with the WorldCover map \cite{zanaga2022worldcover} on the Berlin
scene is 22 to 28 points below the accuracy on the EuroSAT test split; the two measures
differ in their classes, so the size of this drop is indicative. The quantum kernel without
entanglement on these 512 inputs and the RBF kernel on the same inputs are the most accurate models
on the test split, both with 94.5\%, and their maps of Berlin are nearly identical
(Fig.~\ref{fig:ground}c).

\begin{figure*}[t]
\centering
\includegraphics[width=\textwidth]{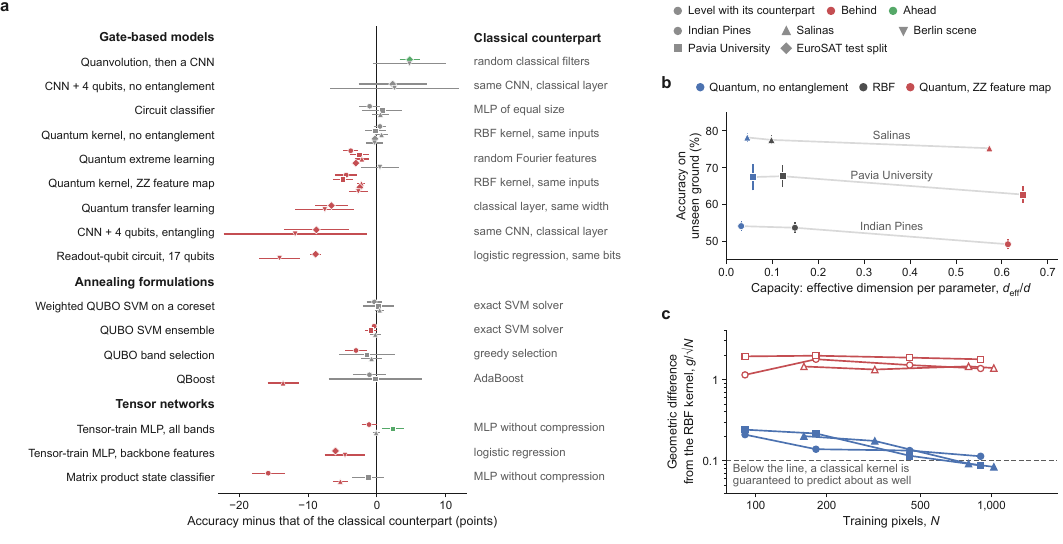}
\caption{\textbf{Every model beside its classical counterpart.} \pl{a},~Accuracy of each quantum,
annealing, and tensor-network model minus the accuracy of its classical counterpart, with one mark
per dataset: mean of 10 training draws with a 95\% interval. A model is level with its
counterpart where the interval includes zero. \pl{b},~Overall accuracy on the held-out blocks against
the effective dimension of the read-out as a share of its parameters, for three kernels on the same
eight inputs, with one standard deviation over 10 training draws. \pl{c},~Geometric
difference from the RBF kernel to the two quantum kernels; an open mark means that the
training-error term exceeds its bound, so that no guarantee follows. The marks in \pl{b} and \pl{c}
name the scene as in \pl{a}.}\label{fig:counterparts}
\end{figure*}

\section{The best quantum models equal their counterpart}

In 48 direct comparisons, the model is level with its classical counterpart in
22, behind in 24, and ahead in 2
(Fig.~\ref{fig:counterparts}a). The quantum kernel without entanglement is within 0.7
points of the RBF kernel on all five datasets. On the held-out blocks of Pavia University,
it is the most accurate of the 13 models with 68.5\%, and the RBF kernel on
the same inputs has 68.4\%.

Entanglement lowers the accuracy. The ZZ kernel, whose feature map entangles the qubits, is
2.3 to 5.0 points behind the RBF kernel on all five datasets, and a convolutional
neural network (CNN) with an entangling four-qubit layer is behind the same CNN with a classical
layer, whereas without the entangling gates the two are level. The annealing formulations are level
with their classical solvers in 8 of 12 comparisons and
ahead in none. The two models that are ahead are a CNN on quanvolution filters on the
EuroSAT test split and a tensor-train network on Pavia University.
When the models are asked only for industrial, residential, or any other class on the Berlin scene,
the CNN with a four-qubit layer without entanglement is the most accurate of 23 models
with a mean recall of 96.4\%, and the same CNN with a classical layer has
96.2\%.

With one qubit per input, a quantum kernel reaches 96.5\% on the standard training and
test sets of Indian Pines, as the RBF kernel on the same inputs does, which is approximately
15 points above a published transformer \cite{hong2022spectralformer}. The inputs
describe windows of up to 27~pixels, so this lead shows the value of spatial context and not the value
of a model. The measurement shots are the practical limit: with 10,000 shots per expectation value, the
projected quantum kernel \cite{huang2021power} loses approximately 7 points on the
held-out blocks of Indian Pines, because an expectation value differs between pixels by only
2 to 8 times the shot noise.

\section{The inputs matter more than the model family}

Under the usual random split, spatial features raise the overall accuracy of every model by
6 to 31 points, whereas the models differ from each other by 2 to 5 points once they
receive the same features (Fig.~\ref{fig:ground}d). However, these features do not carry over to
unseen ground in the same way. On the held-out blocks, they raise the SVM on Pavia University by
approximately 15 points and lower it on Indian Pines by approximately
8 points, where a block is approximately 14~pixels wide. Hence, which features help
depends on whether the test pixels lie beside the training pixels.

\section{Capacity does not predict accuracy}

The effective dimension \cite{abbas2021power} measures the capacity of a model, i.e., the richness of
the functions that it can represent. As a share of the parameters, the effective dimension of the ZZ
kernel is 4 to 6 times that of the RBF kernel, and the ZZ kernel is less accurate on all three scenes (Fig.~\ref{fig:counterparts}b). Over all models,
the rank correlation between the effective dimension and the accuracy on the held-out blocks ranges
from \ensuremath{-}0.49 to +0.19 over the scenes.

The geometric difference $g$ \cite{huang2021power} tells whether a quantum kernel can predict better
than a classical kernel on $N$ training samples. From the RBF kernel to the quantum kernel without
entanglement, $g$ is 0.08 to 0.11 times $\sqrt N$ at 100 training pixels per class, which is at or
below our threshold in 4 of 9 cases of scene and training draw
(Fig.~\ref{fig:counterparts}c). An RBF kernel is then guaranteed to predict about as well, and it
does. For the ZZ kernel, $g$ is 1.4 to 1.8 times $\sqrt N$, but its training-error term exceeds the
bound, so that $g$ gives no guarantee in either direction. Labels that favour the ZZ kernel can be
constructed: on labels along the direction in which the two kernels differ most, it scores
67\% against 54\% for the RBF kernel, whereas on the land-cover
labels of the same pixels it scores 26\% against 82\%.

\begin{figure*}[t]
\centering
\includegraphics[width=\textwidth]{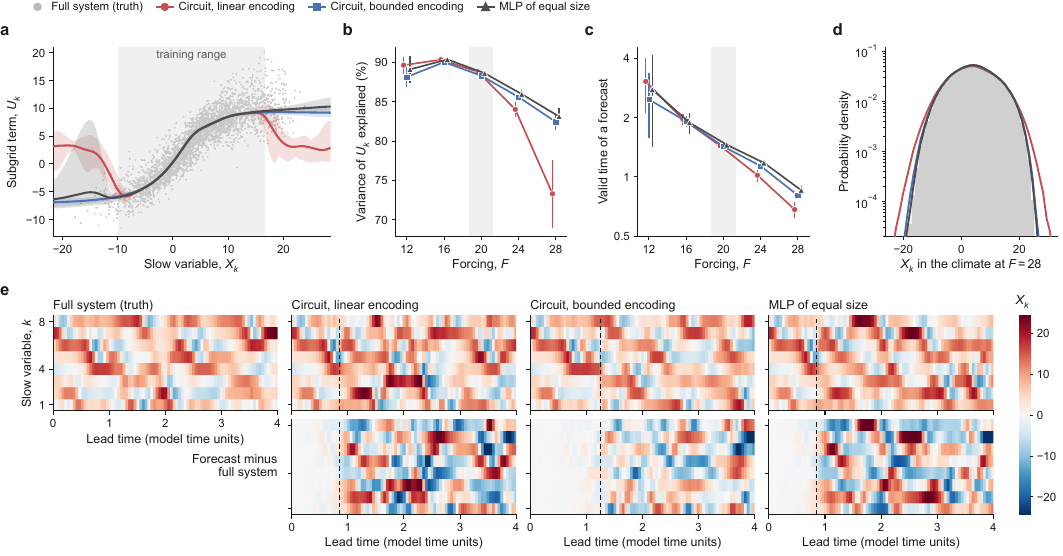}
\caption{\textbf{A quantum circuit inside the two-scale Lorenz-96 system.} \pl{a},~Subgrid term
against the slow variable in the full system at $F=28$ and closures that read $X_k$ alone: mean
and range of ten training draws. \pl{b},~Variance of the subgrid term that the closures with
five inputs explain. \pl{c},~Time in model time units until the error of a forecast exceeds
0.4 standard deviations. In \pl{b} and \pl{c}, the bars give one standard deviation over
ten training draws, and the shaded forcing is the training climate. \pl{d},~Distribution of
the slow variables at $F=28$ in the full system (grey) and with each closure.
\pl{e},~The first test forecast at $F=28$ with the closures of the first training draw,
and the forecast minus the full system below it; a dashed line marks where the forecast stops being
valid. The averages over all 100 forecasts and all draws are in
\pl{c}.}\label{fig:climate}
\end{figure*}

\section{In a climate model, the encoding decides}

The two-scale Lorenz-96 system \cite{lorenz1996predictability} couples slow variables $X_k$, which
stand for the scales that a climate model resolves, to fast variables. A closure estimates the
effect $U_k$ of the fast variables, i.e., the subgrid term, from the slow variables alone. We train
all closures at the forcing $F=20$, the training climate, and run the system with each of them
at five forcings. The quantum closure is a circuit with five qubits and
51 parameters, and its counterpart is a multilayer perceptron (MLP) with the same
number of parameters.

In the training climate, the two are level: both explain 89\% of the variance of $U_k$, and
the forecasts of the system stay valid equally long (Fig.~\ref{fig:climate}b,c), approximately
four times as long as without a closure. Outside the training climate, the encoding of
the inputs decides. With the linear encoding, a rotation angle grows with its input, so that the
circuit is periodic in each input \cite{schuld2021effect}. Beyond the range of the training data, it
turns back towards zero, whereas the subgrid term levels off (Fig.~\ref{fig:climate}a). At $F=28$,
this circuit explains 73\% of the variance against 83\% for the MLP, and the
system visits values of $X_k$ that the full system does not visit (Fig.~\ref{fig:climate}d). We
therefore bound the angles, so that an input adds less than one radian per layer. The circuit then
explains 82\%, which is close to the MLP and not above it: against the MLP on the same
bounded inputs, it is level in four and behind in two of the comparisons
above the training climate.

\section{Discussion}

The fidelity of two product states is a product of one-qubit overlaps, and for small rotation angles
it approaches a Gaussian function of the distance between the inputs. At the scales that
cross-validation chooses, the quantum kernel without entanglement is thus an RBF kernel in another
notation, and its accuracy is a result about the inputs and not about a quantum model. The matrix of
the ZZ kernel is close to the identity, which agrees with the concentration of quantum kernels
\cite{thanasilp2024exponential}: such a kernel fits the training pixels and little else, unless the
labels follow the particular directions in which it differs from a classical kernel, and land-cover
labels do not. In the climate model, the family of functions matters most where there are no training
data, and the bound helps because it keeps every input within less than one period.

A comparison depends on its comparators and on its test bed. With a single classical comparator, the
paired tests placed three models ahead at some training size; with the classical counterpart of each
model added, none of them is ahead. In the climate model, the circuit with the bounded encoding was ahead of
all classical closures in five of six comparisons when the closures were
fitted to the tendency over one forecast step. This lead stemmed from a mismatch between that target and
the time-stepping scheme and not from the circuit. Hence, it seems reasonable to test a quantum model on
data from outside its training region, beside its classical counterpart and at least one further
classical model on the same inputs, and to check the test bed before a lead is attributed to the model.

Our results come
from exact simulations of circuits with at most 17~qubits or with a structure that is easy to
simulate. The held-out blocks use one partition of each scene, the scores on the Berlin scene are
agreements with another map, and the climate result rests on one small system. We will repeat the
comparisons with sampled measurement outcomes and with device noise, and we will extend the benchmark
to radar images and to further scenes outside the training sets.

\section{Methods}
{\small
\paragraph{Data and protocols} EuroSAT \cite{helber2019eurosat} has 27,000 Sentinel-2 patches of
$64\times64$ pixels in ten classes, of which 80\% are for training. The Berlin scene is a
Sentinel-2 image of 26~June 2026, cut into 3,969 patches; its classes are merged into five land-cover
groups for the comparison with WorldCover. Pavia University (103 bands, nine classes), Indian Pines
\cite{baumgardner2015indian} (200 bands), and Salinas (204 bands) are cut into 50, 100, and 50 blocks,
and 100 training pixels per class are drawn from 30\% of the blocks. We choose the hyperparameters by
cross-validation on the training data, with folds grouped by block, refit every fitted step inside each
fold, and tune a quantum model and its counterpart over the same grid.

\paragraph{Models} A quantum kernel is the fidelity $k(x,x')=\lvert\langle\psi(x)\vert\psi(x')\rangle\rvert^2$
of two encoded states. The ZZ feature map \cite{havlicek2019supervised} applies
$\exp(i\sum_j x_jZ_j+i\sum_{j<k}(\pi-x_j)(\pi-x_k)Z_jZ_k)$ after Hadamard gates, twice; the kernel
without entanglement \cite{miroszewski2023detecting} omits the second sum. Both act on eight principal
components unless stated, and the kernels on 512 inputs use a Nystr\"om approximation. The other models
follow published articles: data re-uploading circuits \cite{perezsalinas2020data}, quantum extreme
learning \cite{dao2026breaking}, quantum transfer learning \cite{mari2020transfer}, a readout-qubit
circuit \cite{farhi2018classification}, quanvolution \cite{henderson2020quanvolutional}, SVMs
\cite{willsch2020support} and boosting \cite{neven2008training} as quadratic unconstrained binary
optimization (QUBO), and tensor networks \cite{stoudenmire2016supervised,novikov2015tensorizing}. The
projected quantum kernel \cite{huang2021power} is a Gaussian kernel on the expectation values of the
Pauli operators on each qubit, with one qubit per input; we simulate it in closed form for one layer
and as a matrix product state for up to four.

\paragraph{Classical counterparts} The counterpart of a quantum kernel is an SVM with the RBF kernel on
the same inputs. That of a trained circuit is an MLP or a classical layer of the same size, or a logistic
regression on the same bits. Fixed random circuits are compared with random Fourier features or random
classical filters, a QUBO with an exact solver, a greedy selection, or AdaBoost, and a tensor network with
an MLP without compression or a logistic regression on the same inputs.

\paragraph{Metrics} For features $\Phi\in\mathbb{R}^{N\times d}$ and $\kappa=N/(2\pi\log N)$, the effective
dimension of the read-out is $d_{\mathrm{eff}}=\log\det(I+\kappa\hat F)/\log\kappa$ with the Fisher
matrix $\hat F$ normalized to the trace $d$. The geometric difference from a classical kernel $K_C$ to
a quantum kernel $K_Q$ is $g=\lVert\sqrt{K_Q}K_C^{-1}\sqrt{K_Q}\rVert_\infty^{1/2}$, in its regularized
form; we fixed the threshold $g\le0.1\sqrt N$ before this computation, when the accuracies of
earlier comparisons were known. The intervals of
Fig.~\ref{fig:counterparts}a are $t$-intervals of differences paired over the training draws, which
share one set of test pixels.

\paragraph{Climate model} The slow variables follow
\begin{equation*}
\dot X_k=-X_{k-1}(X_{k-2}-X_{k+1})-X_k+F-U_k,\quad U_k=\frac{hc}{b}\sum_{j\in k}Y_j,
\end{equation*}
where $F$ is the forcing and $Y_j$ are the fast variables. We use eight slow and 256 fast variables with
$h=1$ and $b=c=10$ \cite{arnold2013stochastic}, 4,096 training samples per draw, and
100 test trajectories per forcing with other random starts. The reduced system calls the
closure once per time step of a fourth-order Runge-Kutta scheme, and the five inputs are $X_k$ and its two
neighbours on each side. The circuit has three layers of input rotations, trainable rotations, and a
ring of CNOT gates. Its angles are $s_{\ell j}z_j$, with the standardized input $z_j$ and a free scale
$s_{\ell j}$ in the linear encoding, and with $z_j$ squashed to $(-1,1)$ by an arctangent and
$\lvert s_{\ell j}\rvert<1$ in the bounded encoding.
\par}

\section{Code and data availability}
{\small\noindent
The code, the result files, and a technical report with every study are at
\url{https://github.com/sozoluffy/QC4SI}. The scripts that computed the effective dimension, the geometric
difference, and the paired tests are not part of the repository; their result files are. The
hyperspectral scenes are those of the collection of the Computational Intelligence Group of the
University of the Basque Country. The land-use reference of the three-class task is
\copyright{} OpenStreetMap contributors, available under the Open Database License.\par}

\section{Use of AI assistance}
{\small\noindent
Claude Fable~5.2 (Anthropic), used as a coding agent, generated and iteratively refined the code of the
benchmark, ran the experiments, and drafted the first version of this article, from the written requests
and under the direction of the author. OpenAI Codex added further experiments and reviewed a part of
the work.\par}

\balance


{\small\begin{thebibliography}{10}
\expandafter\ifx\csname url\endcsname\relax
  \def\url#1{\texttt{#1}}\fi
\expandafter\ifx\csname urlprefix\endcsname\relax\def\urlprefix{URL }\fi
\providecommand{\bibinfo}[2]{#2}
\providecommand{\eprint}[2][]{\url{#2}}

\bibitem{havlicek2019supervised}
\bibinfo{author}{Havlíček, V.} \emph{et~al.}
\newblock \bibinfo{title}{{Supervised learning with quantum-enhanced feature
  spaces}}.
\newblock \emph{\bibinfo{journal}{Nature}} \textbf{\bibinfo{volume}{567}},
  \bibinfo{pages}{209--212} (\bibinfo{year}{2019}).

\bibitem{delilbasic2021quantum}
\bibinfo{author}{Delilbasic, A.} \emph{et~al.}
\newblock \bibinfo{title}{{Quantum Support Vector Machine Algorithms for Remote
  Sensing Data Classification}}.
\newblock In \emph{\bibinfo{booktitle}{2021 IEEE International Geoscience and
  Remote Sensing Symposium IGARSS}}, \bibinfo{pages}{2608--2611}
  (\bibinfo{year}{2021}).

\bibitem{gawron2020multi}
\bibinfo{author}{Gawron, P.} \& \bibinfo{author}{Lewinski, S.}
\newblock \bibinfo{title}{{Multi-Spectral Image Classification with Quantum
  Neural Network}}.
\newblock In \emph{\bibinfo{booktitle}{IGARSS 2020 - 2020 IEEE International
  Geoscience and Remote Sensing Symposium}}, \bibinfo{pages}{3513--3516}
  (\bibinfo{year}{2020}).

\bibitem{otgonbaatar2022classification}
\bibinfo{author}{Otgonbaatar, S.} \& \bibinfo{author}{Datcu, M.}
\newblock \bibinfo{title}{{Classification of Remote Sensing Images With
  Parameterized Quantum Gates}}.
\newblock \emph{\bibinfo{journal}{IEEE Geoscience and Remote Sensing Letters}}
  \textbf{\bibinfo{volume}{19}}, \bibinfo{pages}{1--5} (\bibinfo{year}{2022}).

\bibitem{sebastianelli2022circuit}
\bibinfo{author}{Sebastianelli, A.}, \bibinfo{author}{Zaidenberg, D.~A.},
  \bibinfo{author}{Spiller, D.}, \bibinfo{author}{Le~Saux, B.} \&
  \bibinfo{author}{Ullo, S.}
\newblock \bibinfo{title}{{On Circuit-Based Hybrid Quantum Neural Networks for
  Remote Sensing Imagery Classification}}.
\newblock \emph{\bibinfo{journal}{IEEE Journal of Selected Topics in Applied
  Earth Observations and Remote Sensing}} \textbf{\bibinfo{volume}{15}},
  \bibinfo{pages}{565--580} (\bibinfo{year}{2022}).

\bibitem{cavallaro2020approaching}
\bibinfo{author}{Cavallaro, G.}, \bibinfo{author}{Willsch, D.},
  \bibinfo{author}{Willsch, M.}, \bibinfo{author}{Michielsen, K.} \&
  \bibinfo{author}{Riedel, M.}
\newblock \bibinfo{title}{{Approaching Remote Sensing Image Classification with
  Ensembles of Support Vector Machines on the D-Wave Quantum Annealer}}.
\newblock In \emph{\bibinfo{booktitle}{IGARSS 2020 - 2020 IEEE International
  Geoscience and Remote Sensing Symposium}}, \bibinfo{pages}{1973--1976}
  (\bibinfo{year}{2020}).

\bibitem{otgonbaatar2021quantum}
\bibinfo{author}{Otgonbaatar, S.} \& \bibinfo{author}{Datcu, M.}
\newblock \bibinfo{title}{{A Quantum Annealer for Subset Feature Selection and
  the Classification of Hyperspectral Images}}.
\newblock \emph{\bibinfo{journal}{IEEE Journal of Selected Topics in Applied
  Earth Observations and Remote Sensing}} \textbf{\bibinfo{volume}{14}},
  \bibinfo{pages}{7057--7065} (\bibinfo{year}{2021}).

\bibitem{otgonbaatar2023quantumb}
\bibinfo{author}{Otgonbaatar, S.} \& \bibinfo{author}{Kranzlmüller, D.}
\newblock \bibinfo{title}{{Quantum-Inspired Tensor Network for Earth Science}}.
\newblock In \emph{\bibinfo{booktitle}{IGARSS 2023 - 2023 IEEE International
  Geoscience and Remote Sensing Symposium}}, \bibinfo{pages}{788--791}
  (\bibinfo{year}{2023}).

\bibitem{tennie2023quantum}
\bibinfo{author}{Tennie, F.} \& \bibinfo{author}{Palmer, T.~N.}
\newblock \bibinfo{title}{{Quantum Computers for Weather and Climate
  Prediction: The Good, the Bad, and the Noisy}}.
\newblock \emph{\bibinfo{journal}{Bulletin of the American Meteorological
  Society}} \textbf{\bibinfo{volume}{104}}, \bibinfo{pages}{E488--E500}
  (\bibinfo{year}{2023}).

\bibitem{schwabe2025opportunities}
\bibinfo{author}{Schwabe, M.} \emph{et~al.}
\newblock \bibinfo{title}{{Opportunities and challenges of quantum computing
  for climate modeling}}.
\newblock \emph{\bibinfo{journal}{Environmental Data Science}}
  \textbf{\bibinfo{volume}{4}}, \bibinfo{pages}{e35} (\bibinfo{year}{2025}).

\bibitem{pastori2026quantum}
\bibinfo{author}{Pastori, L.}, \bibinfo{author}{Grundner, A.},
  \bibinfo{author}{Eyring, V.} \& \bibinfo{author}{Schwabe, M.}
\newblock \bibinfo{title}{{Quantum neural networks for cloud cover
  parameterizations in climate models}}.
\newblock \emph{\bibinfo{journal}{Machine Learning: Earth}}
  \textbf{\bibinfo{volume}{2}}, \bibinfo{pages}{015008} (\bibinfo{year}{2026}).

\bibitem{liang2017sampling}
\bibinfo{author}{Liang, J.} \emph{et~al.}
\newblock \bibinfo{title}{{On the Sampling Strategy for Evaluation of
  Spectral-Spatial Methods in Hyperspectral Image Classification}}.
\newblock \emph{\bibinfo{journal}{IEEE Transactions on Geoscience and Remote
  Sensing}} \textbf{\bibinfo{volume}{55}}, \bibinfo{pages}{862--880}
  (\bibinfo{year}{2017}).

\bibitem{geiss2017effect}
\bibinfo{author}{Gei{\ss}, C.}, \bibinfo{author}{Aravena~Pelizari, P.},
  \bibinfo{author}{Schrade, H.}, \bibinfo{author}{Brenning, A.} \&
  \bibinfo{author}{Taubenb{\"o}ck, H.}
\newblock \bibinfo{title}{{On the Effect of Spatially Non-Disjoint Training and
  Test Samples on Estimated Model Generalization Capabilities in Supervised
  Classification With Spatial Features}}.
\newblock \emph{\bibinfo{journal}{IEEE Geoscience and Remote Sensing Letters}}
  \textbf{\bibinfo{volume}{14}}, \bibinfo{pages}{2008--2012}
  (\bibinfo{year}{2017}).

\bibitem{bowles2024better}
\bibinfo{author}{Bowles, J.}, \bibinfo{author}{Ahmed, S.} \&
  \bibinfo{author}{Schuld, M.}
\newblock \bibinfo{title}{{Better than classical? The subtle art of
  benchmarking quantum machine learning models}}.
\newblock \bibinfo{howpublished}{Preprint at arXiv:2403.07059}
  (\bibinfo{year}{2024}).

\bibitem{huang2021power}
\bibinfo{author}{Huang, H.-Y.} \emph{et~al.}
\newblock \bibinfo{title}{{Power of data in quantum machine learning}}.
\newblock \emph{\bibinfo{journal}{Nature Communications}}
  \textbf{\bibinfo{volume}{12}}, \bibinfo{pages}{2631} (\bibinfo{year}{2021}).

\bibitem{delilbasic2026large}
\bibinfo{author}{Delilbasic, A.} \emph{et~al.}
\newblock \bibinfo{title}{{Large-Scale Quantum Kernels for Hyperspectral Data
  Classification}}.
\newblock \emph{\bibinfo{journal}{IEEE Journal of Selected Topics in Applied
  Earth Observations and Remote Sensing}} \textbf{\bibinfo{volume}{19}},
  \bibinfo{pages}{30237--30256} (\bibinfo{year}{2026}).

\bibitem{zanaga2022worldcover}
\bibinfo{author}{Zanaga, D.} \emph{et~al.}
\newblock \bibinfo{title}{{ESA WorldCover 10 m 2021 v200}}.
\newblock \bibinfo{howpublished}{Zenodo} (\bibinfo{year}{2022}).

\bibitem{hong2022spectralformer}
\bibinfo{author}{Hong, D.} \emph{et~al.}
\newblock \bibinfo{title}{{SpectralFormer: Rethinking Hyperspectral Image
  Classification With Transformers}}.
\newblock \emph{\bibinfo{journal}{IEEE Transactions on Geoscience and Remote
  Sensing}} \textbf{\bibinfo{volume}{60}}, \bibinfo{pages}{1--15}
  (\bibinfo{year}{2022}).

\bibitem{abbas2021power}
\bibinfo{author}{Abbas, A.} \emph{et~al.}
\newblock \bibinfo{title}{{The power of quantum neural networks}}.
\newblock \emph{\bibinfo{journal}{Nature Computational Science}}
  \textbf{\bibinfo{volume}{1}}, \bibinfo{pages}{403--409}
  (\bibinfo{year}{2021}).

\bibitem{lorenz1996predictability}
\bibinfo{author}{Lorenz, E.~N.}
\newblock \bibinfo{title}{{Predictability -- a problem partly solved}}.
\newblock In \bibinfo{editor}{Palmer, T.} \& \bibinfo{editor}{Hagedorn, R.}
  (eds.) \emph{\bibinfo{booktitle}{Predictability of Weather and Climate}},
  \bibinfo{pages}{40--58} (\bibinfo{publisher}{Cambridge University Press},
  \bibinfo{year}{2006}).
\newblock \bibinfo{note}{First published in the proceedings of the ECMWF
  Seminar on Predictability, 1996}.

\bibitem{schuld2021effect}
\bibinfo{author}{Schuld, M.}, \bibinfo{author}{Sweke, R.} \&
  \bibinfo{author}{Meyer, J.~J.}
\newblock \bibinfo{title}{{Effect of data encoding on the expressive power of
  variational quantum-machine-learning models}}.
\newblock \emph{\bibinfo{journal}{Physical Review A}}
  \textbf{\bibinfo{volume}{103}}, \bibinfo{pages}{032430}
  (\bibinfo{year}{2021}).

\bibitem{thanasilp2024exponential}
\bibinfo{author}{Thanasilp, S.}, \bibinfo{author}{Wang, S.},
  \bibinfo{author}{Cerezo, M.} \& \bibinfo{author}{Holmes, Z.}
\newblock \bibinfo{title}{{Exponential concentration in quantum kernel
  methods}}.
\newblock \emph{\bibinfo{journal}{Nature Communications}}
  \textbf{\bibinfo{volume}{15}}, \bibinfo{pages}{5200} (\bibinfo{year}{2024}).

\bibitem{helber2019eurosat}
\bibinfo{author}{Helber, P.}, \bibinfo{author}{Bischke, B.},
  \bibinfo{author}{Dengel, A.} \& \bibinfo{author}{Borth, D.}
\newblock \bibinfo{title}{{EuroSAT: A Novel Dataset and Deep Learning Benchmark
  for Land Use and Land Cover Classification}}.
\newblock \emph{\bibinfo{journal}{IEEE Journal of Selected Topics in Applied
  Earth Observations and Remote Sensing}} \textbf{\bibinfo{volume}{12}},
  \bibinfo{pages}{2217--2226} (\bibinfo{year}{2019}).

\bibitem{baumgardner2015indian}
\bibinfo{author}{Baumgardner, M.~F.}, \bibinfo{author}{Biehl, L.~L.} \&
  \bibinfo{author}{Landgrebe, D.~A.}
\newblock \bibinfo{title}{{220 Band AVIRIS Hyperspectral Image Data Set: June
  12, 1992 Indian Pine Test Site 3}}.
\newblock \bibinfo{howpublished}{Purdue University Research Repository}
  (\bibinfo{year}{2015}).

\bibitem{miroszewski2023detecting}
\bibinfo{author}{Miroszewski, A.} \emph{et~al.}
\newblock \bibinfo{title}{{Detecting Clouds in Multispectral Satellite Images
  Using Quantum-Kernel Support Vector Machines}}.
\newblock \emph{\bibinfo{journal}{IEEE Journal of Selected Topics in Applied
  Earth Observations and Remote Sensing}} \textbf{\bibinfo{volume}{16}},
  \bibinfo{pages}{7601--7613} (\bibinfo{year}{2023}).

\bibitem{perezsalinas2020data}
\bibinfo{author}{Pérez-Salinas, A.}, \bibinfo{author}{Cervera-Lierta, A.},
  \bibinfo{author}{Gil-Fuster, E.} \& \bibinfo{author}{Latorre, J.~I.}
\newblock \bibinfo{title}{{Data re-uploading for a universal quantum
  classifier}}.
\newblock \emph{\bibinfo{journal}{Quantum}} \textbf{\bibinfo{volume}{4}},
  \bibinfo{pages}{226} (\bibinfo{year}{2020}).

\bibitem{dao2026breaking}
\bibinfo{author}{Dao, T.} \emph{et~al.}
\newblock \bibinfo{title}{{Breaking concentration barriers for quantum extreme
  learning on digital quantum processors}}.
\newblock \bibinfo{howpublished}{Preprint at arXiv:2603.13005}
  (\bibinfo{year}{2026}).

\bibitem{mari2020transfer}
\bibinfo{author}{Mari, A.}, \bibinfo{author}{Bromley, T.~R.},
  \bibinfo{author}{Izaac, J.}, \bibinfo{author}{Schuld, M.} \&
  \bibinfo{author}{Killoran, N.}
\newblock \bibinfo{title}{{Transfer learning in hybrid classical-quantum neural
  networks}}.
\newblock \emph{\bibinfo{journal}{Quantum}} \textbf{\bibinfo{volume}{4}},
  \bibinfo{pages}{340} (\bibinfo{year}{2020}).

\bibitem{farhi2018classification}
\bibinfo{author}{Farhi, E.} \& \bibinfo{author}{Neven, H.}
\newblock \bibinfo{title}{{Classification with Quantum Neural Networks on Near
  Term Processors}}.
\newblock \bibinfo{howpublished}{Preprint at arXiv:1802.06002}
  (\bibinfo{year}{2018}).

\bibitem{henderson2020quanvolutional}
\bibinfo{author}{Henderson, M.}, \bibinfo{author}{Shakya, S.},
  \bibinfo{author}{Pradhan, S.} \& \bibinfo{author}{Cook, T.}
\newblock \bibinfo{title}{{Quanvolutional neural networks: powering image
  recognition with quantum circuits}}.
\newblock \emph{\bibinfo{journal}{Quantum Machine Intelligence}}
  \textbf{\bibinfo{volume}{2}}, \bibinfo{pages}{2} (\bibinfo{year}{2020}).

\bibitem{willsch2020support}
\bibinfo{author}{Willsch, D.}, \bibinfo{author}{Willsch, M.},
  \bibinfo{author}{De~Raedt, H.} \& \bibinfo{author}{Michielsen, K.}
\newblock \bibinfo{title}{{Support vector machines on the D-Wave quantum
  annealer}}.
\newblock \emph{\bibinfo{journal}{Computer Physics Communications}}
  \textbf{\bibinfo{volume}{248}}, \bibinfo{pages}{107006}
  (\bibinfo{year}{2020}).

\bibitem{neven2008training}
\bibinfo{author}{Neven, H.}, \bibinfo{author}{Denchev, V.~S.},
  \bibinfo{author}{Rose, G.} \& \bibinfo{author}{Macready, W.~G.}
\newblock \bibinfo{title}{{Training a Binary Classifier with the Quantum
  Adiabatic Algorithm}}.
\newblock \bibinfo{howpublished}{Preprint at arXiv:0811.0416}
  (\bibinfo{year}{2008}).

\bibitem{stoudenmire2016supervised}
\bibinfo{author}{Stoudenmire, E.~M.} \& \bibinfo{author}{Schwab, D.~J.}
\newblock \bibinfo{title}{{Supervised Learning with Quantum-Inspired Tensor
  Networks}}.
\newblock \bibinfo{howpublished}{Preprint at arXiv:1605.05775}
  (\bibinfo{year}{2016}).

\bibitem{novikov2015tensorizing}
\bibinfo{author}{Novikov, A.}, \bibinfo{author}{Podoprikhin, D.},
  \bibinfo{author}{Osokin, A.} \& \bibinfo{author}{Vetrov, D.}
\newblock \bibinfo{title}{{Tensorizing Neural Networks}}.
\newblock \bibinfo{howpublished}{Preprint at arXiv:1509.06569}
  (\bibinfo{year}{2015}).

\bibitem{arnold2013stochastic}
\bibinfo{author}{Arnold, H.~M.}, \bibinfo{author}{Moroz, I.~M.} \&
  \bibinfo{author}{Palmer, T.~N.}
\newblock \bibinfo{title}{{Stochastic parametrizations and model uncertainty in
  the Lorenz '96 system}}.
\newblock \emph{\bibinfo{journal}{Philosophical Transactions of the Royal
  Society A}} \textbf{\bibinfo{volume}{371}}, \bibinfo{pages}{20110479}
  (\bibinfo{year}{2013}).

\end{thebibliography}}
\end{document}